\documentclass[english,a4paper,twocolumn,amsmath,amssymb,tightenlines,superscriptaddress,reprint]{revtex4-2}
\usepackage{bm}
\usepackage{graphicx,xcolor}
\usepackage{soul}
\definecolor{linkcolor}{HTML}{004191}
\usepackage[colorlinks,linkcolor=linkcolor,citecolor=linkcolor, urlcolor=linkcolor]{hyperref}
\usepackage{physics}
\usepackage{mlmodern}

\newcommand{\IInt}[3]{\int_{#2}^{#3}\dd #1\;}
\renewcommand{\vec}[1]{\bm{\mathbf{#1}}}

\newcommand{\eps}{\varepsilon}

\newcommand{\vhi}{\varphi}
\newcommand{\sig}{\sigma}
\newcommand{\om}{\omega}

\newcommand{\kT}{k_\text{B}T}
\newcommand{\x}{\vec r}
\newcommand{\X}{\vec R}

\begin{document}

\title{Symmetry breaking and directed motion of vesicle-based modular microswimmers}

\author{Niklas Glatthorn}
\affiliation{Institute for Theoretical Physics IV, University of Stuttgart, Heisenbergstr.~3, 70569 Stuttgart, Germany}
\author{Selcan Karaz}
\affiliation{Physical Intelligence Department, Max Planck Institute for Intelligent Systems, 70569 Stuttgart, Germany}
\affiliation{Institute for Biomedical Engineering, ETH Zurich, 8092 Zurich, Switzerland}
\author{Robin Bebon}
\affiliation{Institute for Theoretical Physics IV, University of Stuttgart, Heisenbergstr.~3, 70569 Stuttgart, Germany}
\author{Gaurav Gardi}
\affiliation{Physical Intelligence Department, Max Planck Institute for Intelligent Systems, 70569 Stuttgart, Germany}
\author{Metin Sitti}
\affiliation{Physical Intelligence Department, Max Planck Institute for Intelligent Systems, 70569 Stuttgart, Germany}
\affiliation{School of Medicine and College of Engineering, Ko\c{c} University, Istanbul 34450, Turkey}
\author{Thomas Speck}
\email{thomas.speck@itp4.uni-stuttgart.de}
\affiliation{Institute for Theoretical Physics IV, University of Stuttgart, Heisenbergstr.~3, 70569 Stuttgart, Germany}

\begin{abstract}
    Giant unilamellar vesicles (GUVs) constitute a promising platform for microrobotic applications, yet achieving autonomous motility of these highly deformable compartments remains challenging. Recent experiments [Adv. Mater. \textbf{38}, e12036 (2026)] demonstrate that under applied electric fields, GUVs and passive microparticles can self-assemble into self-propelling modular microswimmers. Nevertheless, the physical mechanisms driving this emergent directed motion remain theoretically elusive. Here, we study a schematic model combining planar electrohydrodynamic flows with direct steric interactions to model these GUV--microparticle assemblies. We demonstrate that self-propulsion can emerge through non-reciprocal hydrodynamic forces arising from asymmetric field-induced flows around the composite structure. Our results offer a framework for exploiting non-reciprocal interactions in soft active matter and informing the design of reconfigurable, cell-like microrobots.
\end{abstract}

\maketitle


\section{Introduction}

Microrobotics is a rapidly evolving field driven by the need to navigate and perform localized tasks within complex environments~\cite{jiang22} with a view on biomedical applications~\cite{sonntag19,wang21,llacerwintle21,bozuyuk24}. Beyond the design of synthetic microswimmers based on rigid colloidal particles, such as metallic rods or solid Janus spheres~\cite{bechinger16,liu23,patinopadial25}, recent efforts include soft, deformable particles such as microgels and elastomeric capsules~\cite{medinasanchez18} capable of altering their morphology in response to local stresses~\cite{manning23}. Within this class of soft active matter, giant unilamellar vesicles (GUVs) have emerged as a highly versatile structural platform encapsulating large internal volumes~\cite{dimova19}. Bounded by a continuously deformable lipid bilayer, GUVs can alter their morphology in response to internal and external stresses. Actuation has been achieved through enclosing bacteria and synthetic self-propelled colloidal particles~\cite{vutukuri20,takatori20,park22,lee23,kumar26}. Interactions of vesicles with molecular solutes can be used to realize chemotactic motion~\cite{wang26}. To actuate these structures externally without chemical fuels, alternating current (AC) electric fields~\cite{dimova07,dimova09,willems25} can generate electrohydrodynamic flows along polarizable interfaces~\cite{bazant10}. These flows mediate long-range hydrodynamic interactions, enabling the active manipulation of microscale assemblies.

Directed motion on the microscale requires symmetry breaking, typically achieved explicitly through asymmetric surface properties~\cite{golestanian07}. A range of phoretic mechanisms can be used to exploit this asymmetry together with local gradients to drive hydrodynamic flows. However, also isotropic particles can undergo directed motion through spontaneous symmetry breaking~\cite{michelin13,michelin23,shi25}. The minimal theoretical ingredients are non-equilibrium and a feedback that leads to an instability through bifurcation. Such symmetry breaking in small assemblies of colloidal particles leads to active translation and rotation in the presence of effective non-reciprocal interactions that break action--reaction symmetry in mixtures of isotropic and patchy particles~\cite{soto14,ivlev15,saha19,loos26}, which has been exploited to design a range of composite modular microswimmers~\cite{niu18,niu18a,schmidt19,wang20,aubret21,vankesteren23,peng24,alharraq25}. Physically, non-reciprocal interactions can be mediated through hydrodynamic flows (maintained, e.g., through solute exchange~\cite{meredith20}, ion exchange, or electric fields~\cite{bishop23}) but also optical~\cite{reisenbauer24} and acoustical forces~\cite{wu25,brown26}.

\begin{figure*}
    \centering
    \includegraphics[scale=1]{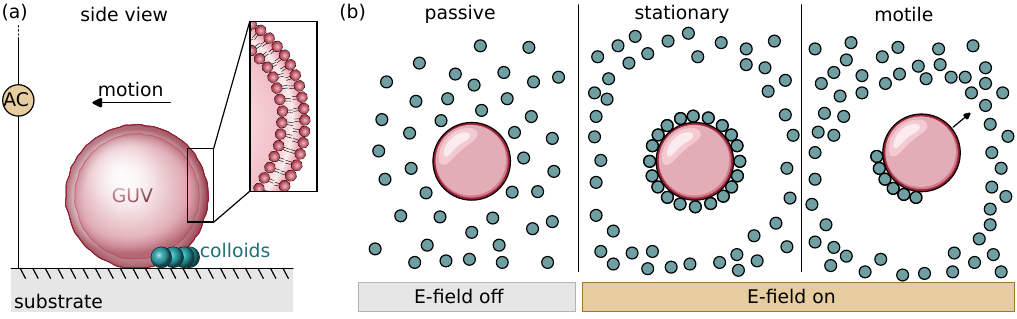}
    \caption{Assembly of a modular GUV microswimmer. (a) Side view of the GUV--microparticle assembly as experimentally observed in Ref.~\cite{karaz26}. Sedimented microparticles attach to a GUV under an applied AC electric field, which leads to directed motion if the particles accumulate sufficiently asymmetric. (b) Simplified top-view sketches that depict the different modes of operation. In the absence of an electric field, the system is passive and particles and vesicle undergo Brownian diffusion. If an (AC) electric field is applied, vesicle-colloid assemblies form, which are surrounded by a depletion zone. Depending on the spatial distribution of the attached microparticles the vesicle is either stationary (homogeneous) or motile exhibiting persistent directed motion (inhomogeneous).}
    \label{fig:sketch}
\end{figure*}

Our recent experiments have demonstrated that exposing a mixture of GUVs and rigid passive microparticles to an AC field triggers self-assembly into a modular microswimmer that exhibits persistent self-propelled motion~\cite{karaz26}, cf. Fig.~\ref{fig:sketch}. In the absence of an applied field, the passive particles diffuse freely. As soon as the field is turned on, passive particles aggregate in a small region close to the vesicle surrounded by a depletion zone, which can (at least partially) be attributed to electroosmotic solvent flows generated by the lipids in the presence of an AC field~\cite{dimova09,bazant10}. As long as the distribution of passive particles is homogeneous, the composite aggregate undergoes isotropic diffusion. For certain parameters, this symmetry can be broken spontaneously and the vesicle undergoes persistent directed motion [Fig.~\ref{fig:sketch}(b)]. This motion is fueled by the work performed by the external electric field and maintains the inhomogeneous distribution of passive particles. In our previous work~\cite{karaz26}, the assembly was mainly attributed to dielectrophoretic interactions~\cite{voldman06} (see also Refs.~\cite{sharma21,vanderham24} for vesicle--microparticle interactions). Instead, here we explore the non-reciprocal interplay of hydrodynamic flows generated by the vesicle with direct steric forces between lipids and the passive colloidal microparticles as a physical mechanism able to generate directed motion of GUV--microparticle assemblies.


\section{Results and discussion}

\subsection{The model}

We consider a suspension of passive colloidal microparticles (1\,$\mu\text{m}$ diameter) moving in the vicinity of a lipid bilayer vesicle (5-10\,$\mu\text{m}$ diameter). For simplicity, we assume that the microparticles sediment close to the bottom and we consider the two-dimensional projection with overdamped equations of motion
\begin{equation}
    \dot\x_i = \vec v(\x_i-\X) - \mu\nabla_i U + \sqrt{2D}\bm\xi_i.
    \label{eq:lang}
\end{equation}
We assume that the vesicle generates a flow field $\vec v(\x)$ advecting the microparticles. Steric interactions between the vesicle located at $\X$ and the microparticles located at $\x_i$, as well as from interactions among the microparticles themselves, are encoded in the potential energy $U=\sum_i u(|\x_i-\X|)$. Particle motion in response to these forces is governed by the mobility $\mu$, and $D=\kT\mu$ is the bare diffusion coefficient with temperature $T$ and Boltzmann's constant $k_\text{B}$. Fluctuations enter through zero-mean, unit variance Gaussian noise $\bm\xi_i$.

\subsection{Simulations}

\begin{figure}
    \centering
    \includegraphics[scale=1]{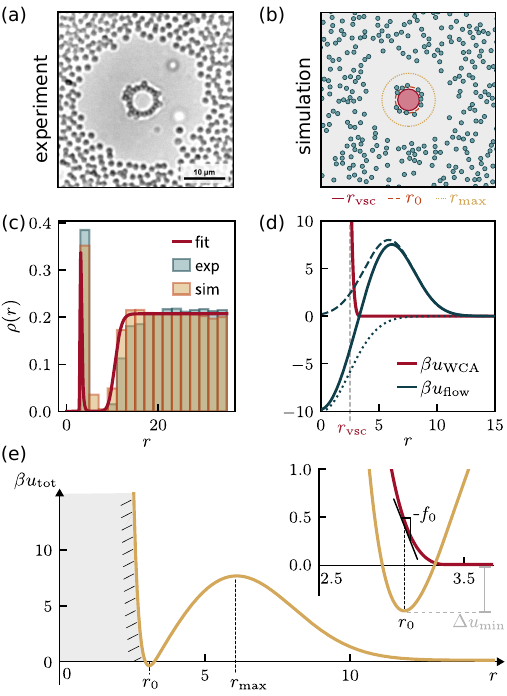}
    \caption{Quantifying interactions. (a)~Microscopy image and (b)~simulation snapshot of a stationary GUV-colloid assembly. (c)~Radial distribution function of microparticles obtained from experiments (teal bars) which is fitted by $\rho(r) = \rho_\text{b} e^{-\beta u_\text{tot}}$ (red line). Simulation results obtained by employing the fitted potentials are depicted in yellow. (d)~Reciprocal component of the interaction potential, modeled by the short-ranged WCA potential $u_\text{WCA}$ (red) [Eq.~\eqref{eq:WCA}], together with the non-reciprocal flow-induced effective potential $u_\text{flow}$ (teal) [Eq.~\eqref{eq:uflow}]. The latter is represented as the superposition of two Gaussian functions, shown separately by the dashed and dotted curves. (e)~Total interaction potential $u_\text{tot}$ experienced by the microparticles. The potential exhibits a global minimum at $r_0 \simeq 3.09$ and a local maximum at $r_\text{max} \simeq 6.13$. Circles with the corresponding radii are indicated in panel~(b) for a vesicle with radius $r_\text{vsc} = 2.5$. Inset: Zoom on the local minima, the position of which defines the force amplitude $f_0 \equiv -\partial_r u_\text{WCA}|_{r_0}$. Parameter values are: $\varepsilon =1$, $A_1 = 8$, $A_2 = -10$, $w_1 \simeq 2.14$, $w_2 \simeq 2.42$, $\Delta_1 \simeq 5.86$, and $\Delta_2 = 0$.}
    \label{fig:potential}
\end{figure}

To gain insight into the physical mechanisms underlying the emergent vesicle dynamics, we numerically integrate the evolution equations [Eq.~\eqref{eq:lang}] for $n=908$ microparticles in the presence of a vesicle. In a first step, we consider a stationary vesicle, located at the center of a square box of size $L \times L$ with $L \simeq 68.2$ and periodic boundary conditions. Unless units are explicitly mentioned, we report dimensionless quantities by measuring lengths in units of the microparticle diameter $\sig$, energies in units of $\kT$, and times in units of $\sig^2/D$. 

The interactions between polarizable vesicle and dielectric microparticles are likely a combination of steric forces, dielectrophoretic forces~\cite{voldman06}, and induced-charge electro-osmosis (ICEO) flows~\cite{bazant10}. In the following, we consider an idealization assuming that the behavior of the system is dictated by the interplay between two interactions of distinct physical origin. First, the microparticles and the GUV exert reciprocal steric forces on one another. Neglecting the deformability of the vesicle, we model both the microparticles and the GUV as rigid bodies and describe their pairwise excluded-volume interactions using the purely repulsive Weeks-Chandler-Andersen (WCA) potential
\begin{align}
    u_\text{WCA}(r; \varepsilon, R_\text{vsc}) \equiv 4\varepsilon \left[ \left( \frac{R_\text{vsc}}{r} \right)^{12} - \left( \frac{R_\text{vsc}}{r}\right)^{6} \right] + \eps
    \label{eq:WCA}
\end{align}
for $r < 2^{1/6}R_\text{vsc}$, and $u_\text{WCA}(r)=0$ otherwise. Here, $r \equiv |\vec R-\vec r|$ denotes the center-to-center distance between the vesicle and a microparticle located at $\vec r$. The minimal center-to-center distance is denoted by $R_\text{vsc} \equiv r_\text{vsc} + \sig/2$, where $r_\text{vsc}$ is the effective vesicle radius [Fig.~\ref{fig:potential}(d)]. The potential strength is set by $\varepsilon$. Similarly, microparticles exert steric forces among themselves, which are captured via the inter-colloid potential $u_\text{C}(r_{ij}) = u_\text{WCA}(r_{ij}, \varepsilon_\text{C}, \sig)$, where $r_{ij}\equiv |\vec r_i-\vec r_j|$ is the separation between particles $i$ and $j$. For simplicity, we set $\varepsilon_\text{C}=\varepsilon$. Collecting terms, the potential energy entering Eq.~\eqref{eq:lang} is given by $U = \sum_i [u_\text{WCA}(r_i) + \sum_{j}u_\text{C}(r_{ij})]$. 

Second, when subjected to an AC electric field, GUVs actively generate persistent solvent flows that advect nearby microparticles~\cite{karaz26}. Experiments [Fig.~\ref{fig:potential}(a)] show a depletion zone, and flow measurements using tracer particles corroborate that the flow in the plane of the passive particles is converging close to the GUV and diverging further away. Exploiting its radial symmetry, we express the flow field
\begin{equation}
    \vec v(\x-\vec R) = -\mu\nabla u_\text{flow}(\x-\vec R)
\end{equation}
through an effective potential rather than explicitly resolving the underlying hydrodynamics~\cite{niu18a}. As an ansatz, we model $u_\text{flow}$ as the superposition of two Gaussian contributions, allowing us to reproduce both the short-ranged attraction close to the vesicle surface and the intermediate repulsion observed experimentally [cf. Fig.~\ref{fig:potential}(b)]. Specifically, we employ
\begin{align}
    \beta u_\text{flow}(r)
    = \sum_{j=1}^2 A_j e^{-\frac{(r-\Delta_j)^2}{2w_j^2}},
    \label{eq:uflow}
\end{align}
where we absorb the inverse thermal energy $\beta=(\kT)^{-1}$ in the amplitudes $A_{\{1, 2\}}$, denote widths by $w_{\{1, 2\}}$, and prescribe the extrema positions through $\Delta_{\{1, 2\}}$.

For a particular vesicle, a set of model parameters is extracted by fitting experimentally measured radial density distribution around a symmetrically coated stationary vesicle according to $\rho(r) = \rho_\text{b} e^{-\beta u _\text{tot}}$ [Fig.~\ref{fig:potential}(c)]. Simulations performed at the same bulk density $\rho_\text{b} \simeq 0.207$ show excellent agreement with the experimental data in Fig.~\ref{fig:potential}(c). Both the steric and flow contributions are plotted in Fig.~\ref{fig:potential}(d). The total potential energy $u_\text{tot}(r)=u_\text{WCA}(r)+u_\text{flow}(r)$ is shown in Fig.~\ref{fig:potential}(e). It exhibits a barrier at $r_\text{max}$ and a minimum at $r_0$ close to the effective vesicle radius.

Importantly, within this reduced ``dry'' description flows induce effective non-reciprocal interactions since the microparticles experience \emph{effective} forces that are not accompanied by a back-action on the vesicle. This apparent violation of action-reaction symmetry is, however, only a consequence of integrating out the solvent degrees of freedom in combination with driving the system out of thermal equilibrium~\cite{loos26}. In the full hydrodynamic system, total momentum remains conserved through momentum transfer to the surrounding fluid.

\subsection{Constant speed simulations}

\begin{figure*}
    \centering
    \includegraphics[scale=1]{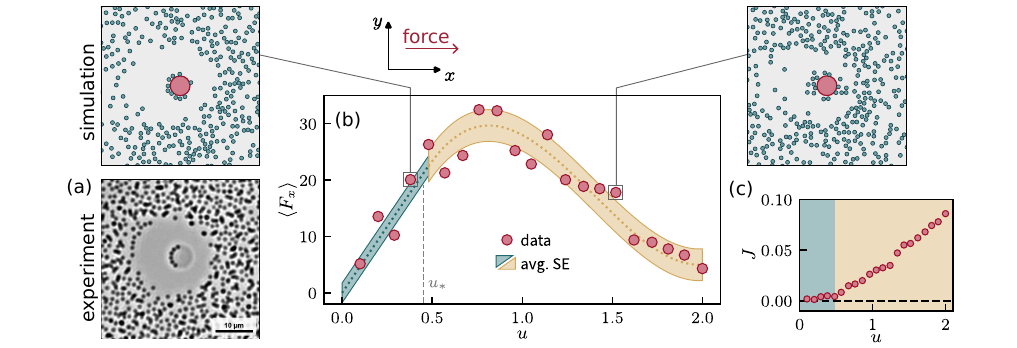}
    \caption{Vesicle in external flow. (a)~Microscopy image of a motile GUV--colloid assembly. (b)~The $x$-component of the average force, $\langle F_x \rangle$, exerted on the vesicle as a function of the drift speed $u$ imposed on the microparticles. Dotted lines serve as guides to the eye and correspond to a linear fit (teal) and a cubic fit (yellow) to the data in the two respective regimes. Shaded regions indicate the averaged standard error (SE). Insets show representative simulation snapshots for the two highlighted values of $u$. The dashed line indicates the predicted speed $u_\ast$ of the vesicle. (c)~Average particle flux $J$ through the depletion zone as a function of $u$. The background shading indicates the two regimes identified in panel~(b).}
    \label{fig:fvsu}
\end{figure*}

With the interactions mapped out, we now turn to the case of a motile vesicle [cf. Fig.~\ref{fig:sketch}(b)]. We orient the coordinate system such that the $x$-axis is aligned with the vesicle's direction of motion. In our simulations, we prescribe a constant speed $u$ of the vesicle and measure the force due to the microparticles. Switching to the comoving frame of reference induces an additional uniform flow $\vec u=-u\vec e_x$ advecting the colloidal microparticles in Eq.~\eqref{eq:lang}. To accommodate the anisotropy of the prescribed flow, we perform simulations in an elongated box of size $L_x \times L_y$, with dimensions $L_x = 3L$ and $L_y = L$, that contains $n=2724$ microparticles. Periodic boundary conditions are imposed in both spatial directions.

We sweep the drift speed $u$ and record the steric forces exerted on the GUV by the surrounding microparticles. By symmetry, the average force component transverse to the drift direction vanishes, $\langle F_y \rangle = 0$, allowing us to focus on the longitudinal component $\langle F_x \rangle$, as shown in Fig.~\ref{fig:fvsu}(b). Remarkably, the force is a non-monotonic function of $u$: it initially increases approximately linearly with drift speed, reaches a maximum, and subsequently decreases at larger $u$.

To elucidate this behavior, we additionally measure the particle flux through the depletion zone by counting the number of particles entering the attractive region of the effective flow potential with $r \leq r_\text{max}$ [Fig.~\ref{fig:potential}(e)]. A comparison between Figs.~\ref{fig:fvsu}(b) and (c) reveals that the linear regime of $\langle F_x\rangle$ coincides with a negligible particle flux $J$, i.e., the number of trapped particles remains constant. This closely resembles the situation observed in experiments [cf. Fig.~\ref{fig:fvsu}(a) and the corresponding simulation snapshot]. Conversely, for $u \gtrsim 0.5$ there is a continuous particle exchange between the vesicle-colloid assembly and the surrounding bulk suspension. In this regime, the imposed flow is sufficiently strong to overcome the repulsive potential barrier [cf. Fig.~\ref{fig:potential}(e)], allowing previously trapped particles to escape while simultaneously driving new microparticles into the depletion zone [cf. Fig.~\ref{fig:fvsu}(b)]. 

\subsection{Symmetry breaking}

To expose the physical mechanism of the observed symmetry breaking, we now introduce a minimal model to study the spontaneous onset of directed motion. To this end, we assume that $N$ microparticles are effectively trapped in a circular ring with radius $r_0$ corresponding to the force balance between the induced flow and the steric interactions with the vesicle [i.e., the minimum of $u_\text{tot}$ in Fig.~\ref{fig:potential}(e)]. The state of the assembly is then characterized by the angular particle density $c(\vhi,t)$ along the ring. For a vesicle moving with constant speed the corresponding Smoluchowski equation in the comoving frame reads
\begin{align}
  \partial_tc &= -\frac{1}{r_0}\partial_\vhi(\vec e_\vhi\cdot\vec u c) + \frac{D}{r_0^2}\partial_\vhi^2c \\ &= -\frac{u}{r_0}\partial_\vhi(\sin\vhi c) + \frac{D}{r_0^2}\partial_\vhi^2c,
\end{align}
where the flow is projected onto the tangent and we neglect inter-colloid interactions for now. The microparticles exert a force
\begin{equation}
  \vec F(t) = f_0\IInt{\vhi}{0}{2\pi} \vec e_rc(\vhi,t) = -f_0c_1(t)\vec e_x
  \label{eq:F}
\end{equation}
onto the vesicle, with force magnitude $f_0$ arising from steric interactions only [cf. inset of Fig.~\ref{fig:potential}(e)]. We define the Fourier modes
\begin{equation}
  c_n(t) \equiv \IInt{\vhi}{0}{2\pi} \cos(n\vhi) c(\vhi,t)
  \label{eq:cn}
\end{equation}
with constant $c_0=N$ and $c_1$ determining the force [Eq.~\eqref{eq:F}]. The speed of the vesicle is $u=\mu_0F_x=-u_0c_1$ with $u_0=\mu_0f_0$ and $\mu_0$ the mobility of the vesicle. For repulsive interactions $f_0>0$.

From Eq.~\eqref{eq:cn}, we can derive the hierarchy of coupled evolution equations. The first two read
\begin{align}
    \label{eq:c1}
    \partial_t c_1 &= \frac{1}{2}\frac{u}{r_0}(c_2-c_0) - \frac{D}{r_0^2}c_1, \\
    \partial_t c_2 &= \frac{u}{r_0}(c_3-c_1) - \frac{4D}{r_0^2}c_2
\end{align}
and so on, with each mode coupling to the next higher mode. For a closure, we assume $c_3\simeq 0$ and neglect the time derivative for the second mode so that
\begin{equation}
  c_2 \simeq \frac{u_0r_0}{4D}c_1^2.
\end{equation}
Plugging both expressions into the evolution equation~\eqref{eq:c1} for $c_1$ leads to $\dot c_1=-V'(c_1)$ with ``potential energy''
\begin{equation}
    V(c_1) = \frac{1}{2}ac_1^2 + \frac{1}{4}bc_1^4, \quad
    a \equiv \frac{D}{r_0^2} - \frac{u_0N}{2r_0}, \quad b \equiv \frac{u_0^2}{8D}
\end{equation}
describing the scenario of a pitchfork bifurcation. For $a>0$ the effective potential $V(c_1)$ has a single minimum at $c_1=0$ corresponding to a uniform distribution of microparticles and a vanishing force. In this case diffusion is sufficiently strong to restore the homogeneous distribution after a perturbation. On the other hand, if $u_0N$ overcomes the diffusion so that $a<0$ then $c_1=0$ becomes unstable and two minima emerge at $c_1=\pm\sqrt{-a/b}$ determining the average speed
\begin{equation}
    u_\ast = \frac{2D}{r_0}\sqrt{\frac{Nu_0r_0}{D} - 2}
    \label{eq:u_ast}
\end{equation}
of the vesicle. Without loss of generality, we use $c_1<0$ and positive speeds $u_\ast>0$ since the actual direction of motion in two dimensions is selected spontaneously.

The vesicle is thus pushed by the net force due to the inhomogeneous distribution of microparticles, which are confined to a circular ring. In the experiments and simulations, the microparticles interact through their excluded volume, limiting the ring's occupancy and spatial inhomogeneity. Moreover, out-of-plane motion of microparticles further reduces direct steric effects and is not accounted for in the simulations, increasing the magnitude of $c_1$. To estimate this effect, we have performed additional simulations of non-interacting microparticles confined to a circular ring. The zeroth Fourier mode $c_0$ remains largely unaffected, as the number of trapped particles is primarily controlled by the range $r_\text{max}$ of the attractive regime of the potential and the bulk density $\rho_\text{b}$. In contrast, the asymmetry of the distribution, as encoded in the first Fourier mode $c_1$, is highly susceptible to interaction-induced rearrangements between microparticles. Using the same parameters as before but neglecting interactions between microparticles, we find $u_\ast\approx 0.46$, which is indicated in Fig.~\ref{fig:fvsu}(b) and lies within the linear regime.

Our result agrees with the onset of motility observed in the experiments~\cite{karaz26}. First, directed motion requires to decorate the vesicle with a sufficient number $N$ of microparticles. Second, depending on the applied voltage and frequency $\om$, there is a transition from stationary to motile vesicle that shifts to larger voltages for larger frequencies. Since the flow strength is governed by the ICEO slip velocity $v_\text{ICEO}\propto E_0^2/[1+(\om\tau)^2]$ along the vesicle (with electric field strength $E_0$ and double-layer charging time $\tau$) a transition implies a threshold $\bar v_\text{ICEO}$ in agreement with Eq.~\eqref{eq:u_ast}. Away from the transition, the experiments indicate that the vesicle speed $u\sim v_\text{ICEO}$ scales with the ICEO slip velocity, which enters the theoretical prediction [Eq.~\eqref{eq:u_ast}] through the force strength $f_0$. Assuming $f_0\sim v_\text{ICEO}$ would lead to a different scaling $u_\ast\sim\sqrt{v_\text{ICEO}-\bar v_\text{ICEO}}$ with a prefactor determined by the microparticles. We note, however, that our model for the symmetry breaking is restricted to small $c_1$ and the onset of the spontaneous motion.


\section{Conclusions}

Programmable locomotion at the microscale is a central challenge on the route to realizing cell-mimetic robots with diverse biomedical applications. Achieving multimodal locomotion (the ability to transition between multiple movement modes like swimming, crawling, rolling, and shape-shifting) is essential for these microrobots to navigate complex, unstructured microenvironments such as blood vessels, extracellular matrices, and microfluidic channels. Reconfigurable modular assemblies are emerging as a promising platform. In order to elucidate how non-reciprocal interactions might be exploited in such assemblies, and motivated by recent experiments~\cite{karaz26}, here we have considered schematic interactions that are split into short-range reciprocal forces and longer range non-reciprocal interactions due to electrohydrodynamic flows that are generated through exposing the deformable and polarizable vesicle to an applied electric field. An axisymmetric flow does not directly effect the vesicle, but solvated smaller particles are transported over larger distances. A net force is possible due to the non-reciprocal nature of the interactions: the vesicle experiences steric force whiles the microparticles are additionally advected by the flow. In addition, a net force requires an asymmetric distribution of microparticles, which is sustained through a positive feedback after the system has gone through a pitchfork bifurcation. The propulsion mechanism thus falls into a larger class of surface (or interfacial) inhomogeneities that fuel, and at the same time are maintained by, the directed motion~\cite{schmitt16,michelin23}.


\section*{Conflicts of interest}

There are no conflicts of interest to declare.

\begin{acknowledgments}
	We acknowledge financial support by the Deutsche Forschungsgemeinschaft (DFG) through the collaborative research centers TRR 146 (grant no. 233630050) and SFB 1551 (grant no. 464588647), and through the European Research Council (ERC) Advanced Grant SoMMoR project (grant no. 834531).
\end{acknowledgments}


%

\end{document}